\pdfoutput=1
\documentclass[sigconf]{acmart}
\copyrightyear{2027}
\acmYear{2027}
\setcopyright{cc}
\setcctype{by}
\acmConference[FPGA '27]{Proceedings of the 2027 ACM/SIGDA International Symposium on Field Programmable Gate Arrays}{March 14--16, 2027}{Berkeley, CA, USA}
\acmBooktitle{Proceedings of the 2027 ACM/SIGDA International Symposium on Field Programmable Gate Arrays (FPGA '27), March 14--16, 2027, Berkeley, CA, USA}
\acmDOI{10.1145/3831584.3874736}
\acmISBN{979-8-4007-2875-4/2027/03}

\usepackage{amsfonts}
\usepackage{mathtools}
\usepackage{multirow}
\usepackage{makecell}
\usepackage{subcaption}
\usepackage{xspace}
\usepackage{colortbl}

\usepackage{fancyvrb}
\usepackage{newfloat}
\DeclareFloatingEnvironment[fileext=lol,listname={List of Listings},name=Listing,placement=tbp]{listing}
\input{code/pygments-manni}
\AtBeginDocument{%
  \begingroup\fontfamily{zi4}\fontencoding{T1}\selectfont
    \fontencoding{TS1}\selectfont\endgroup
  \DeclareFontShape{T1}{zi4}{m}{it}{<->ssub*zi4/m/n}{}%
  \DeclareFontShape{TS1}{zi4}{m}{it}{<->ssub*zi4/m/n}{}}

\AtBeginDocument{%
  \widowpenalty=10000 \clubpenalty=10000 \displaywidowpenalty=10000
  \brokenpenalty=10000 \finalhyphendemerits=1000000}

\newcommand{\Name}{\mbox{SwizzleFFT}\xspace}
\newcommand{\HPFFT}{\mbox{HP-FFT}\xspace}
\newcommand{\F}{\mathbb{F}_2}
\newcommand{\xor}{\oplus}

\newcommand{\draftnote}[1]{}
\newcommand{\reviewissue}[2]{}

\newtheorem{definition}{Definition}

\newtheorem{proposition}{Proposition}
\newtheorem{theorem}{Theorem}

\AtBeginDocument{}

\begin{document}
\title[SwizzleFFT: HLS Partitioning with Linear Layouts]{SwizzleFFT: Reusable HLS Memory-Partitioning Library\texorpdfstring{\\}{ }for Butterfly Transforms with Linear Layouts}

\author{Hongzheng Chen}
\affiliation{%
  \institution{Cornell University}
  \city{Ithaca}
  \state{NY}
  \country{USA}}
\email{hzchen@cs.cornell.edu}

\author{Niansong Zhang}
\affiliation{%
  \institution{Cornell University}
  \city{Ithaca}
  \state{NY}
  \country{USA}}
\email{nz264@cornell.edu}

\author{Zhiru Zhang}
\affiliation{%
  \institution{Cornell University}
  \city{Ithaca}
  \state{NY}
  \country{USA}}
\email{zhiruz@cornell.edu}
\renewcommand{\shortauthors}{Hongzheng Chen, Niansong Zhang, and Zhiru Zhang}

\begin{abstract}
Butterfly transforms share regular operand-access patterns across signal processing, machine learning, and cryptography. In high-level synthesis (HLS), however, parallel stages often require custom memory partitions and selection logic because consecutive writes and strided butterfly reads conflict under fixed bank assignments. While GPU kernels avoid similar conflicts with XOR-swizzled layouts on fixed shared memory, HLS must also instantiate memory banks and routing logic, where runtime bank indices can prevent the scheduler from recognizing conflict-free accesses.

We apply linear layouts to butterfly transforms and implement them in \Name, a reusable HLS library. Compile-time rank checks verify that both read and write patterns use distinct banks. For pairs of patterns that vary selected index bits, we prove a minimum two-input XOR count for bank addresses and attain it with pairwise XOR maps. Constant bank indices and conditional lane swaps expose parallel accesses to HLS while separating memory components from butterfly arithmetic.

We demonstrate the library's generality using the fast Fourier transform (FFT), fast Hadamard transform (FHT), and number-theoretic transform (NTT). Against expert HLS baselines on an Alveo U280, FFT achieves up to $7.64\times$ higher throughput and $4.06\times$ lower latency. Iterative FHT provides up to $2.78\times$ higher throughput with the same DSP count and up to 28.9\% fewer BRAMs. For 1,024-point NTTs, streaming achieves up to $1.20\times$ higher throughput and up to 40.2\% fewer LUTs.
\end{abstract}


\maketitle

\section{Introduction}
\label{sec:intro}

Butterfly transforms serve signal processing, machine learning, and cryptography~\cite{garrido2022survey,zhang2026flexllm,choi2026streamntt}. The fast Fourier transform (FFT) powers spectral analysis and Fourier neural operators~\cite{cooley1965algorithm,wu2025turbofno}, the fast Hadamard transform (FHT) rotates activations for quantized inference~\cite{zhang2026flexllm,tseng2024quip,shah2024flashattention3}, and the number-theoretic transform (NTT) accelerates lattice cryptography~\cite{choi2026streamntt,elkady2022multiplier}. Their arithmetic differs, yet regular operand accesses enable shared memory access logic.

High-level synthesis (HLS) makes arithmetic reusable, but memory parallelism remains tied to each design~\cite{cong2011hls,amd2025ug1399,allo2024}. Supplying multiple parallel operands to each stage every cycle requires coordinating memory partitions, access orders, ports, and selection logic. Changing the butterfly stride or parallelism can invalidate these choices even when the arithmetic still applies.

HLS tools expose cyclic, block, and complete partitioning~\cite{amd2025ug1399}. Cyclic and block partitions fix bank indices to static address bits, so a partition suited to consecutive writes can conflict on strided reads. Complete partitioning avoids bank-port limits with registers but consumes substantial flip-flop and LUT resources.

FFT accelerators use stage-dependent partitions~\cite{wang2025hpfft}, while FHT and NTT designs shuffle intermediate results or fuse reorder and compute buffers~\cite{zhang2026flexllm,choi2026streamntt,he2026streamnttbenchmark}. Hardware-specific XOR bank maps also encode parallel accesses~\cite{frailong1985xor,johnson1992conflict,takala2003conflict,chen2022cfntt}, but reusing arithmetic alone does not capture these buffers' access requirements. On GPUs, CuTe composes thread and data layouts, Linear Layouts represents XOR swizzles with binary matrices to optimize read and write patterns~\cite{cecka2026cute,zhou2025linear}, and FFT kernels swizzle shared memory between butterflies and matrix multiplies~\cite{wu2025turbofno}.

To our knowledge, \Name is the first to unify FFT banking, streaming transpositions, and bit-reversal reordering through a reusable linear-layout abstraction in HLS. Beyond isolated XOR bank maps or permutation primitives, this connection turns data movement into an analyzable contract. Producer and consumer accesses share one binary representation despite different orders, compile-time rank tests certify bank-conflict freedom, and coordinate patterns admit a minimum-XOR bank map.

Unlike GPU shared memory, HLS must instantiate memory modules, allocate ports, and manage storage lifetimes, while runtime bank indices can hide conflict-free accesses from the scheduler. \Name lowers contracts into constant-bank accesses and derived lane permutations, exposing parallelism to HLS while overlapping reads and writes. As a result, adjusting a transform's memory parameters regenerates the underlying hardware in ordinary HLS C++ without rewriting arithmetic, allowing different butterfly transforms to share storage and lane-selection components.

{\makeatletter\@beginparpenalty=10000\makeatother
We make the following contributions:
\begin{itemize}
\item We unify FFT banking, transpositions, and reordering in \Name, an open-source reusable HLS linear-layout library\footnote{\url{https://github.com/cornell-zhang/swizzle-fft}} that certifies conflict freedom at compile time and lowers layouts to constant-bank accesses.
\item We prove the minimum bank-address XOR count for pairs of coordinate access patterns and derive lane-selection circuits and port requirements for stage and bit-reversal buffers.
\item We evaluate \Name across FFT (radix-2, radix-4, and radix-8), FHT, and NTT over complex, real, and modular arithmetic. Against expert HLS baselines, throughput improves by up to $7.64\times$ for FFT, $2.78\times$ for iterative FHT, and $1.20\times$ for 1,024-point NTT.
\end{itemize}}

\section{Background}
\label{sec:background}

\begin{figure}[t]
\centering
\includegraphics[width=0.92\columnwidth]{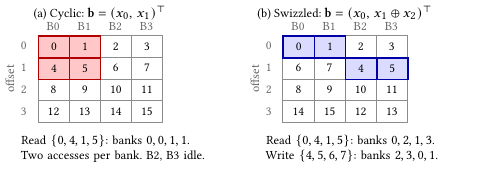}
\caption{Bank assignments for a 16-point, stride-4 stage with $W=4$ banks. Cells give logical indices at each bank and offset.}
\label{fig:motivation}
\Description{Two 4-by-4 bank tables for indices 0 to 15. With cyclic banking, the butterfly reads 0, 4, 1, 5 fall into banks 0, 0, 1, 1. With the swizzled layout, rows with x2 equal to 1 are rotated by two banks, so the same reads use banks 0, 2, 1, 3.}
\end{figure}

\noindent\textbf{Butterfly Transforms.} A radix-2 stage combines pairs of values separated by a power-of-two stride. Let $N=2^n$ be the transform size and $W=2^w$ the number of elements transferred per cycle, or \emph{beat}. At stride $2^s$, each block of $2^{s+1}$ elements pairs its lower half with its upper half. The operand indices are
\[
i=q\,2^{s+1}+r,\qquad j=i+2^s=i\xor2^s,
\]
where $0\le q<N/2^{s+1}$, $0\le r<2^s$, and $\xor$ denotes bitwise XOR. Thus each pair differs only in bit $s$. There are $N/2$ butterflies per stage. Processing $W/2$ butterflies per cycle gives the ideal transform interval of $N/W$ cycles.

An FFT butterfly combines complex sums and differences with a twiddle-factor product~\cite{cooley1965algorithm,wu2025turbofno}. A decimation-in-frequency (DIF) implementation traverses descending strides and produces bit-reversed frequency bins.

The FHT uses real-valued $(a+b,a-b)$ without twiddle products. Output scaling by $1/\sqrt{N}$ makes it orthonormal for quantized inference~\cite{zhang2026flexllm,tseng2024quip,shah2024flashattention3}. The NTT uses sums, differences, and twiddle products modulo a prime $Q$~\cite{choi2026streamntt}. Both preserve the operand-access pattern, allowing all three transforms to share partitioning and lane-selection components.

\noindent\textbf{Linear Layout.} We express bank assignments as binary matrices over $\F=\{0,1\}$, where addition is XOR. An array of $N=2^n$ elements has address vectors $\mathbf{x}=(x_0,\dots,x_{n-1})^{\top}\in\F^n$, with the least significant bit first. Its $W=2^w$ banks use bank vectors $\mathbf{b}=(b_0,\dots,b_{w-1})^{\top}\in\F^w$.

\begin{definition}[Linear layout]\label{def:linear-layout}
A linear layout of $N=2^n$ elements in $W=2^w$ banks is an invertible matrix
\[
L=\begin{bmatrix}S\\A\end{bmatrix}\in\F^{n\times n},
\quad S\in\F^{w\times n},\quad A\in\F^{(n-w)\times n}.
\]
It maps address $\mathbf{x}$ to bank $\mathbf{b}=S\mathbf{x}$ and offset $\mathbf{a}=A\mathbf{x}$.
\end{definition}

Each row of the \emph{layout matrix} $S$ selects address bits whose XOR gives one bank bit, while $A$ supplies the remaining offset bits. Invertibility gives each element a unique bank-offset pair. Simultaneous accesses at distinct addresses $\mathbf{x},\mathbf{y}$ reach distinct banks iff $S\mathbf{x}\ne S\mathbf{y}$, or equivalently $S(\mathbf{x}\xor\mathbf{y})\ne\mathbf{0}$. Thus every nonzero address difference $\mathbf{v}=\mathbf{x}\xor\mathbf{y}$ in a parallel group must satisfy $S\mathbf{v}\ne\mathbf{0}$, where $\mathbf{0}$ is the zero vector and $\mathbf{e}_i$ is the $i$-th basis vector.

Fig.~\ref{fig:motivation} illustrates two layouts for 16 elements in four banks. Cyclic partitioning assigns index $i$ to bank $i\bmod4$ ($b_0=x_0$, $b_1=x_1$), while swizzling replaces the second bank bit with $b_1=x_1\xor x_2$:
\[
S_{\mathrm{cyc}}=\begin{bmatrix}1&0&0&0\\0&1&0&0\end{bmatrix},\quad
S_{\mathrm{swi}}=\begin{bmatrix}1&0&0&0\\0&1&\textcolor{blue!65!black}{\mathbf{1}}&0\end{bmatrix}.
\]
Cyclic partitioning separates consecutive inputs, but stride-4 reads $\{0,4,1,5\}$ reach banks $\{0,0,1,1\}$ because $\{0,4\}$ has difference $\mathbf{e}_2$ with $S_{\mathrm{cyc}}\mathbf{e}_2=\mathbf{0}$. The swizzled map gives $S_{\mathrm{swi}}\mathbf{e}_2=(0,1)^{\top}$, sending the same reads to banks $\{0,2,1,3\}$ and consecutive writes $\{4,5,6,7\}$ to $\{2,3,0,1\}$. Both layouts use offsets $\mathbf{a}=(x_2,x_3)^{\top}$. For example, index 6 has vector $(0,1,1,0)^{\top}$ and occupies bank 0, offset 1. Retaining $x_2$ in the offset recovers $x_1=b_1\xor x_2$, so $L$ is invertible.

\section{Conflict-Free Layout}
\label{sec:layouts}

A buffer must accept producer writes and serve consumer reads through the same banks. We derive conflict tests and a minimum-XOR map, then implement both patterns with banks and lane-selection circuits.

\subsection{Parallel Access Patterns}
\label{sec:access-check}

A stage buffer accepts $W$ consecutive values per beat and supplies the operands of $W/2$ butterflies. The same layout must serve both groups without conflicts. In Fig.~\ref{fig:motivation}, writes to $\{4,5,6,7\}$ vary address bits 0 and 1, while reads of $\{0,4,1,5\}$ vary bits 0 and 2. These varying bits determine the two tests that a shared bank map must pass.

Beats with the same XOR address differences share one conflict test. The \emph{access subspace} $\mathcal{P}\subseteq\F^n$ contains these differences as XOR combinations of $w$ independent vectors, stored as columns of a basis matrix $B$. In beat $t$, the accessed addresses are $\{\mathbf{x}_t\xor\mathbf{p}:\mathbf{p}\in\mathcal{P}\}$, where $\mathbf{x}_t$ is the base address.

Thus the bank map $S$ must distinguish all differences in $\mathcal{P}$. This reduces the conflict test for the entire pattern to its basis $B$~\cite{frailong1985xor,zhou2025linear}:
\begin{equation}\label{eq:conflict}
\operatorname{rank}(SB)=w.
\end{equation}
If the rank is smaller, some nonzero XOR combination of basis vectors maps to zero, so two accesses share a bank. Full rank instead gives $W$ distinct banks. The base $\mathbf{x}_t$ only changes their labels, making one test sufficient for every beat with that pattern. In Fig.~\ref{fig:motivation}, the write basis is $[\mathbf{e}_0\ \mathbf{e}_1]$ and the read basis is $[\mathbf{e}_0\ \mathbf{e}_2]$. The shared map constructed in \S~\ref{sec:bank-construction} must pass both tests, which the buffer enforces at compile time (\S~\ref{sec:layout-contracts}).

\subsection{Shared Bank Map}
\label{sec:bank-construction}

To construct a map that passes both tests, let $\mathcal{U}$ and $\mathcal{V}$ contain the $w$ address-bit positions varied by the producer and consumer. For these coordinate patterns, Eq.~\ref{eq:conflict} requires the columns of $S$ indexed by each set to have rank $w$. We specialize pairwise XOR swizzling~\cite{zhou2025linear} and prove its minimum bank-address cost, counting two-input XOR gates with free wires and fanout.

\begin{theorem}[Minimum-cost bank map]\label{thm:two-pattern}
Let $k=|\mathcal{U}\setminus \mathcal{V}|=|\mathcal{V}\setminus \mathcal{U}|$. Use the bits in $\mathcal{U}\cap \mathcal{V}$ directly and pair each remaining $u_j\in \mathcal{U}\setminus \mathcal{V}$ with a $v_j\in \mathcal{V}\setminus \mathcal{U}$, forming bank bit $x_{u_j}\xor x_{v_j}$. Using the bits outside $\mathcal{U}$ as offsets gives an invertible layout that is conflict-free for both patterns. Its $k$ two-input XOR gates are minimal, even with shared intermediate terms.
\end{theorem}
\begin{proof}
On the producer pattern, each paired $x_{u_j}$ varies while $x_{v_j}$ is fixed, so their XOR is $x_{u_j}$ or its complement. On the consumer pattern, the roles reverse. With the shared bits, these outputs preserve all $w$ independent choices, so Eq.~\ref{eq:conflict} holds for both patterns. Because $v_j\notin \mathcal{U}$, the offset retains $x_{v_j}$, and XORing it with the paired bank bit recovers $x_{u_j}$. All other bits appear directly in the bank or offset, so the layout is invertible.

Any valid bank map must depend on every bit in $\mathcal{U}\cup \mathcal{V}$, since ignoring a bit merges two accesses differing only there. The circuit thus needs at least $w+k$ input bits. Pruning gates unconnected to outputs and viewing the circuit as an undirected graph, each two-input XOR merges at most two components, reducing component count by at most one. Because every final component contains an output, at most $w$ remain, requiring at least $(w+k)-w=k$ gates even with shared terms. The construction uses exactly $k$ gates.
\end{proof}

In Fig.~\ref{fig:motivation}, writes vary $\mathcal{U}=\{0,1\}$ and butterfly reads vary $\mathcal{V}=\{0,2\}$, giving $k=1$, $b_0=x_0$, $b_1=x_1\xor x_2$, and offsets $(x_2,x_3)$.

For a general stage buffer with stride $2^s\ge W$, consecutive writes vary $\mathcal{U}=\{0,\dots,w-1\}$, while $W/2$ butterflies vary the low $w-1$ base bits and stride bit $s$, giving $\mathcal{V}=\{0,\dots,w-2,s\}$. Only positions $w-1$ and $s$ differ, so the theorem gives
\[
b_{w-1}=x_{w-1}\xor x_s,\qquad b_i=x_i\quad(i<w-1),
\]
retaining the high $n-w$ bits as offsets. One XOR separates butterfly partners while keeping writes distinct. A pure bit-selecting map cannot do both because serving consecutive writes consumes all $w$ bank bits, leaving bit $s$ unused and sending partners to the same bank. For $s<w$, each operand group fills one consecutive beat, so $\mathcal{U}=\mathcal{V}$ and cyclic banking suffices.

A bit-reversal buffer accepts consecutive writes ($\mathcal{U}=\{0,\dots,w-1\}$) and reads varying the high positions $\mathcal{V}=\{n-w,\dots,n-1\}$, needing $\min(w,n-w)$ XORs. These stage and bit-reversal maps supply the HLS buffers in \S~\ref{sec:arch}. Similarly, two stage patterns differing in one position need one XOR, and supporting all stages with consecutive writes folds all high bits into the last bank bit with $(n-w)$ XORs, generalizing $w=1$ FFT parity banking~\cite{johnson1992conflict,hsiao2010generalized} with the same lower bound.

\subsection{Memory Ports and Lane Selection}
\label{sec:ports-selection}

The tests in \S~\ref{sec:access-check} limit each read or write beat to one access per bank, so one read and one write port per bank serve both beats in the same cycle. \HPFFT uses $W/2$ cyclic banks per buffer and both ports for reads, requiring a second buffer copy for concurrent~writes~\cite{wang2025hpfft} in Fig.~\ref{fig:architecture}(a). Our layout leaves a write port open in each of $W$ banks, overlapping producer writes and consumer reads in one array without port contention.

We call each parallel input or output position a \emph{lane}. A \emph{lane-selection circuit} maps lanes to banks on writes and restores operand order on reads. For natural-order writes, lane $\ell\in\{0,\dots,W-1\}$ carries index $tW+\ell$ in beat $t$. For stride $2^s\ge W$, the stage map assigns bank
\begin{equation}\label{eq:lane-bank}
b=\ell\xor(x_s W/2).
\end{equation}
The stride bit $x_s$ is shared by the beat: when zero, lanes match bank numbers, and when one, the two halves exchange. Butterfly reads use the same exchange under base bit $x_{w-1}$.

Theorem~\ref{thm:two-pattern} bounds address logic and shows that for $2^s\ge W$, no bit-selecting partition (cyclic or block) can serve both patterns. On an FPGA, the single XOR combines a beat-shared time bit into one select signal, and each path's single layer of $W/2$ swaps ($W$ word-wide 2:1 multiplexers) is also minimal for any XOR-based conflict-free map with fixed lane order because separating butterfly partners changes every lane's bank between beats. Bit reversal uses $k=\min(w,n-w)$ swap layers plus fixed permutations, or $Wk\le W\log_2 W$ multiplexers per path rather than a full crossbar (excluding offset logic and technology mapping). \S~\ref{sec:banked-lowering} lowers these permutations with constant bank indices and conditional selection so HLS sees independent accesses.

\begin{listing*}[t]
\begin{minipage}[t]{0.488\textwidth}
\centering
{\footnotesize\textbf{(a) Stage-buffer storage and constant-bank accesses}}
\vspace{-2pt}
\begin{Verbatim}[commandchars=\\\{\},fontsize=\fontsize{6.3}{7.1}\selectfont,numbers=left,xleftmargin=1.5em,numbersep=4pt]
\PYG{k}{template}\PYG{+w}{ }\PYG{o}{\PYGZlt{}}\PYG{k}{typename}\PYG{+w}{ }\PYG{n+nc}{T}\PYG{p}{,}\PYG{+w}{ }\PYG{k+kt}{int}\PYG{+w}{ }\PYG{n}{w}\PYG{p}{,}\PYG{+w}{ }\PYG{k+kt}{int}\PYG{+w}{ }\PYG{n}{S}\PYG{o}{\PYGZgt{}}
\PYG{k}{struct}\PYG{+w}{ }\PYG{n+nc}{StageBuffer}\PYG{+w}{ }\PYG{p}{\PYGZob{}}\PYG{+w}{ }\PYG{c+c1}{// W=2\PYGZca{}w, H=W/2, static rank checks}
\PYG{+w}{  }\PYG{n}{T}\PYG{+w}{ }\PYG{n}{mem}\PYG{p}{[}\PYG{n}{W}\PYG{p}{][}\PYG{n}{ROWS}\PYG{p}{];}
\PYG{+w}{  }\PYG{n}{StageBuffer}\PYG{p}{()}\PYG{+w}{ }\PYG{p}{\PYGZob{}}
\PYG{c+cp}{\PYGZsh{}pragma HLS array\PYGZus{}partition variable=mem dim=1 complete}
\PYG{+w}{  }\PYG{p}{\PYGZcb{}}
\PYG{+w}{  }\PYG{k+kt}{void}\PYG{+w}{ }\PYG{n}{write}\PYG{p}{(}\PYG{k+kt}{unsigned}\PYG{+w}{ }\PYG{n}{t}\PYG{p}{,}\PYG{+w}{ }\PYG{k}{const}\PYG{+w}{ }\PYG{n}{T}\PYG{+w}{ }\PYG{n}{v}\PYG{p}{[}\PYG{n}{W}\PYG{p}{])}\PYG{+w}{ }\PYG{p}{\PYGZob{}}\PYG{+w}{ }\PYG{c+c1}{// derive row, swap}
\PYG{+w}{    }\PYG{k}{for}\PYG{+w}{ }\PYG{p}{(}\PYG{k+kt}{unsigned}\PYG{+w}{ }\PYG{n}{b}\PYG{+w}{ }\PYG{o}{=}\PYG{+w}{ }\PYG{l+m+mi}{0}\PYG{p}{;}\PYG{+w}{ }\PYG{n}{b}\PYG{+w}{ }\PYG{o}{\PYGZlt{}}\PYG{+w}{ }\PYG{n}{W}\PYG{p}{;}\PYG{+w}{ }\PYG{n}{b}\PYG{o}{++}\PYG{p}{)}\PYG{+w}{ }\PYG{p}{\PYGZob{}}
\PYG{c+cp}{\PYGZsh{}pragma HLS unroll}
\PYG{+w}{      }\PYG{n}{mem}\PYG{p}{[}\PYG{n}{b}\PYG{p}{][}\PYG{n}{row}\PYG{p}{]}\PYG{+w}{ }\PYG{o}{=}\PYG{+w}{ }\PYG{n}{swap}\PYG{+w}{ }\PYG{o}{?}\PYG{+w}{ }\PYG{n}{v}\PYG{p}{[}\PYG{n}{b}\PYG{+w}{ }\PYG{o}{\PYGZca{}}\PYG{+w}{ }\PYG{n}{H}\PYG{p}{]}\PYG{+w}{ }\PYG{o}{:}\PYG{+w}{ }\PYG{n}{v}\PYG{p}{[}\PYG{n}{b}\PYG{p}{];}
\PYG{+w}{    }\PYG{p}{\PYGZcb{}}
\PYG{+w}{  }\PYG{p}{\PYGZcb{}}
\PYG{+w}{  }\PYG{k+kt}{void}\PYG{+w}{ }\PYG{n}{read}\PYG{p}{(}\PYG{k+kt}{unsigned}\PYG{+w}{ }\PYG{n}{t}\PYG{p}{,}\PYG{+w}{ }\PYG{n}{T}\PYG{+w}{ }\PYG{n}{lo}\PYG{p}{[}\PYG{n}{H}\PYG{p}{],}\PYG{+w}{ }\PYG{n}{T}\PYG{+w}{ }\PYG{n}{hi}\PYG{p}{[}\PYG{n}{H}\PYG{p}{])}\PYG{+w}{ }\PYG{p}{\PYGZob{}}\PYG{+w}{ }\PYG{c+c1}{// row\PYGZus{}lo/hi, swap}
\PYG{+w}{    }\PYG{n}{T}\PYG{+w}{ }\PYG{n}{a}\PYG{p}{[}\PYG{n}{W}\PYG{p}{];}
\PYG{+w}{    }\PYG{k}{for}\PYG{+w}{ }\PYG{p}{(}\PYG{k+kt}{unsigned}\PYG{+w}{ }\PYG{n}{b}\PYG{+w}{ }\PYG{o}{=}\PYG{+w}{ }\PYG{l+m+mi}{0}\PYG{p}{;}\PYG{+w}{ }\PYG{n}{b}\PYG{+w}{ }\PYG{o}{\PYGZlt{}}\PYG{+w}{ }\PYG{n}{W}\PYG{p}{;}\PYG{+w}{ }\PYG{n}{b}\PYG{o}{++}\PYG{p}{)}\PYG{+w}{ }\PYG{p}{\PYGZob{}}
\PYG{c+cp}{\PYGZsh{}pragma HLS unroll}
\PYG{+w}{      }\PYG{n}{a}\PYG{p}{[}\PYG{n}{b}\PYG{p}{]}\PYG{+w}{ }\PYG{o}{=}\PYG{+w}{ }\PYG{n}{mem}\PYG{p}{[}\PYG{n}{b}\PYG{p}{][((}\PYG{n}{b}\PYG{+w}{ }\PYG{o}{\PYGZgt{}=}\PYG{+w}{ }\PYG{n}{H}\PYG{p}{)}\PYG{+w}{ }\PYG{o}{!=}\PYG{+w}{ }\PYG{n}{swap}\PYG{p}{)}\PYG{+w}{ }\PYG{o}{?}\PYG{+w}{ }\PYG{n}{row\PYGZus{}hi}\PYG{+w}{ }\PYG{o}{:}\PYG{+w}{ }\PYG{n}{row\PYGZus{}lo}\PYG{p}{];}
\PYG{+w}{    }\PYG{p}{\PYGZcb{}}\PYG{+w}{ }\PYG{c+c1}{// exchange lane halves of a[] to form lo and hi}
\PYG{+w}{  }\PYG{p}{\PYGZcb{}}
\PYG{p}{\PYGZcb{};}
\end{Verbatim}
\end{minipage}\hfill
\begin{minipage}[t]{0.488\textwidth}
\centering
{\footnotesize\textbf{(b) Concrete stage caller ($N=16$, $W=4$, stride $2^S$)}}
\vspace{-2pt}
\begin{Verbatim}[commandchars=\\\{\},fontsize=\fontsize{6.3}{7.1}\selectfont,numbers=left,xleftmargin=1.5em,numbersep=4pt]
\PYG{k}{template}\PYG{+w}{ }\PYG{o}{\PYGZlt{}}\PYG{k+kt}{int}\PYG{+w}{ }\PYG{n}{S}\PYG{o}{\PYGZgt{}}
\PYG{k+kt}{void}\PYG{+w}{ }\PYG{n}{banked\PYGZus{}stage}\PYG{p}{(}\PYG{n}{hls}\PYG{o}{::}\PYG{n}{stream}\PYG{o}{\PYGZlt{}}\PYG{n}{Beat4}\PYG{o}{\PYGZgt{}\PYGZam{}}\PYG{+w}{ }\PYG{n}{in}\PYG{p}{,}
\PYG{+w}{                  }\PYG{n}{hls}\PYG{o}{::}\PYG{n}{stream}\PYG{o}{\PYGZlt{}}\PYG{n}{Beat4}\PYG{o}{\PYGZgt{}\PYGZam{}}\PYG{+w}{ }\PYG{n}{out}\PYG{p}{)}\PYG{+w}{ }\PYG{p}{\PYGZob{}}
\PYG{+w}{  }\PYG{k}{using}\PYG{+w}{ }\PYG{n}{Buf}\PYG{+w}{ }\PYG{o}{=}\PYG{+w}{ }\PYG{n}{swizzle}\PYG{o}{::}\PYG{n}{StageBuffer}\PYG{o}{\PYGZlt{}}\PYG{k+kt}{float}\PYG{p}{,}\PYG{+w}{ }\PYG{l+m+mi}{2}\PYG{p}{,}\PYG{+w}{ }\PYG{n}{S}\PYG{o}{\PYGZgt{}}\PYG{p}{;}
\PYG{+w}{  }\PYG{n}{Buf}\PYG{+w}{ }\PYG{n}{buf}\PYG{p}{;}
\PYG{+w}{  }\PYG{k}{for}\PYG{+w}{ }\PYG{p}{(}\PYG{k+kt}{unsigned}\PYG{+w}{ }\PYG{n}{t}\PYG{+w}{ }\PYG{o}{=}\PYG{+w}{ }\PYG{l+m+mi}{0}\PYG{p}{;}\PYG{+w}{ }\PYG{n}{t}\PYG{+w}{ }\PYG{o}{\PYGZlt{}}\PYG{+w}{ }\PYG{l+m+mi}{4}\PYG{+w}{ }\PYG{o}{+}\PYG{+w}{ }\PYG{n}{Buf}\PYG{o}{::}\PYG{n}{LAG}\PYG{p}{;}\PYG{+w}{ }\PYG{o}{++}\PYG{n}{t}\PYG{p}{)}\PYG{+w}{ }\PYG{p}{\PYGZob{}}
\PYG{c+cp}{\PYGZsh{}pragma HLS pipeline II=1}
\PYG{+w}{    }\PYG{n}{Beat4}\PYG{+w}{ }\PYG{n}{y}\PYG{p}{;}
\PYG{+w}{    }\PYG{k}{if}\PYG{+w}{ }\PYG{p}{(}\PYG{n}{t}\PYG{+w}{ }\PYG{o}{\PYGZgt{}=}\PYG{+w}{ }\PYG{n}{Buf}\PYG{o}{::}\PYG{n}{LAG}\PYG{p}{)}\PYG{+w}{ }\PYG{p}{\PYGZob{}}\PYG{+w}{ }\PYG{c+c1}{// read beat c = t \PYGZhy{} LAG}
\PYG{+w}{      }\PYG{k+kt}{float}\PYG{+w}{ }\PYG{n}{lo}\PYG{p}{[}\PYG{l+m+mi}{2}\PYG{p}{],}\PYG{+w}{ }\PYG{n}{hi}\PYG{p}{[}\PYG{l+m+mi}{2}\PYG{p}{];}
\PYG{+w}{      }\PYG{n}{buf}\PYG{p}{.}\PYG{n}{read}\PYG{p}{(}\PYG{n}{t}\PYG{+w}{ }\PYG{o}{\PYGZhy{}}\PYG{+w}{ }\PYG{n}{Buf}\PYG{o}{::}\PYG{n}{LAG}\PYG{p}{,}\PYG{+w}{ }\PYG{n}{lo}\PYG{p}{,}\PYG{+w}{ }\PYG{n}{hi}\PYG{p}{);}
\PYG{+w}{      }\PYG{k}{for}\PYG{+w}{ }\PYG{p}{(}\PYG{k+kt}{unsigned}\PYG{+w}{ }\PYG{n}{m}\PYG{+w}{ }\PYG{o}{=}\PYG{+w}{ }\PYG{l+m+mi}{0}\PYG{p}{;}\PYG{+w}{ }\PYG{n}{m}\PYG{+w}{ }\PYG{o}{\PYGZlt{}}\PYG{+w}{ }\PYG{l+m+mi}{2}\PYG{p}{;}\PYG{+w}{ }\PYG{o}{++}\PYG{n}{m}\PYG{p}{)}\PYG{+w}{ }\PYG{p}{\PYGZob{}}
\PYG{c+cp}{\PYGZsh{}pragma HLS unroll}
\PYG{+w}{        }\PYG{n}{y}\PYG{p}{.}\PYG{n}{lane}\PYG{p}{[}\PYG{l+m+mi}{2}\PYG{o}{*}\PYG{n}{m}\PYG{p}{]}\PYG{+w}{ }\PYG{o}{=}\PYG{+w}{ }\PYG{n}{lo}\PYG{p}{[}\PYG{n}{m}\PYG{p}{]}\PYG{o}{+}\PYG{n}{hi}\PYG{p}{[}\PYG{n}{m}\PYG{p}{];}\PYG{+w}{ }\PYG{n}{y}\PYG{p}{.}\PYG{n}{lane}\PYG{p}{[}\PYG{l+m+mi}{2}\PYG{o}{*}\PYG{n}{m}\PYG{o}{+}\PYG{l+m+mi}{1}\PYG{p}{]}\PYG{+w}{ }\PYG{o}{=}\PYG{+w}{ }\PYG{n}{lo}\PYG{p}{[}\PYG{n}{m}\PYG{p}{]}\PYG{o}{\PYGZhy{}}\PYG{n}{hi}\PYG{p}{[}\PYG{n}{m}\PYG{p}{];}
\PYG{+w}{      }\PYG{p}{\PYGZcb{}}
\PYG{+w}{    }\PYG{p}{\PYGZcb{}}
\PYG{+w}{    }\PYG{k}{if}\PYG{+w}{ }\PYG{p}{(}\PYG{n}{t}\PYG{+w}{ }\PYG{o}{\PYGZlt{}}\PYG{+w}{ }\PYG{l+m+mi}{4}\PYG{p}{)}\PYG{+w}{ }\PYG{n}{buf}\PYG{p}{.}\PYG{n}{write}\PYG{p}{(}\PYG{n}{t}\PYG{p}{,}\PYG{+w}{ }\PYG{n}{in}\PYG{p}{.}\PYG{n}{read}\PYG{p}{().}\PYG{n}{lane}\PYG{p}{);}\PYG{+w}{ }\PYG{c+c1}{// write beat t}
\PYG{+w}{    }\PYG{k}{if}\PYG{+w}{ }\PYG{p}{(}\PYG{n}{t}\PYG{+w}{ }\PYG{o}{\PYGZgt{}=}\PYG{+w}{ }\PYG{n}{Buf}\PYG{o}{::}\PYG{n}{LAG}\PYG{p}{)}\PYG{+w}{ }\PYG{n}{out}\PYG{p}{.}\PYG{n}{write}\PYG{p}{(}\PYG{n}{y}\PYG{p}{);}
\PYG{+w}{  }\PYG{p}{\PYGZcb{}}
\PYG{p}{\PYGZcb{}}
\end{Verbatim}
\end{minipage}
\vspace{-9pt}
\caption{(a) Stage-buffer storage and constant-bank accesses, omitting control and lane-selection details. (b) Concrete caller for a four-lane sum/difference stage at stride $2^S$, where changing \texttt{S} regenerates the bank map, row addresses, and read lag.}
\label{lst:reuse}
\Description{Two side-by-side C++ code listings. Panel a shows the StageBuffer template owning banked storage with unrolled constant-bank read and write loops. Panel b shows a concrete banked_stage function that instantiates StageBuffer for four lanes and stride 2 to the S, pipelining overlapped reads, butterflies, and writes in one loop.}
\end{listing*}

\section{Reusable HLS Implementation}
\label{sec:arch}

\Name is a header-only HLS C++ library. Storage templates implement banks, offsets, and lane selection. Pipeline templates compose stages, and butterfly policies supply arithmetic.

\subsection{Compile-Time Layout Contracts}
\label{sec:layout-contracts}

At compile time, a buffer rejects layouts violating \S~\ref{sec:access-check}. Rows of $S$ and basis vectors of $\mathcal{P}$ are bit masks, bank bits take masked index parities, and binary elimination checks independence (Eq.~\ref{eq:conflict}). Bit-reversal buffers verify natural writes and reversed reads separately, independent of payload type. These checks certify conflict freedom for declared patterns (and accept general bit-linear maps), while arithmetic, storage lifetime, II, clock rate, and lowering of arbitrary maps remain separate.

\subsection{Banked Buffer Lowering}
\label{sec:banked-lowering}

Runtime bank expressions such as $S\mathbf{x}$ can make HLS serialize conflict-free accesses. \Name exposes independence by unrolling over physical banks so each copy uses a constant bank index with runtime offsets and conditional lane swaps (\S~\ref{sec:ports-selection}).

\texttt{StageBuffer<T,w,S>} in Listing~\ref{lst:reuse}(a) owns \texttt{mem[W][ROWS]} for stride $2^s\ge W$ (with \texttt{S} denoting $s$) and completely partitions the first dimension into $W$ banks. Callers invoke \texttt{buf.write(t, v)} and \texttt{buf.read(t, lo, hi)}. Eq.~\ref{eq:lane-bank} makes bank $b$ select \texttt{v[b]} or \texttt{v[b\^{}H]} ($H=W/2$), while reads select between two offsets $2^{s-w}$ apart and restore operand order with the same exchange.

Listing~\ref{lst:reuse}(b) shows a concrete 16-point, four-lane stage caller. Each pipelined iteration writes beat \texttt{t} and, starting at $\texttt{Buf::LAG}=2^{s-w}+1$, reads beat \texttt{t - Buf::LAG} into $W/2$ pairs \texttt{lo} and \texttt{hi}, offset by $2^s$, before emitting one beat. Because the bank XOR, row addresses, \texttt{ROWS} (two circular blocks of $2^{s+1}$ samples), and \texttt{LAG} all derive from \texttt{S}, changing the stride edits only one template argument. In \Name, \texttt{banked\_stage} applies this loop to batches with a butterfly policy for twiddles, and the top-level \texttt{fft\_banked} API chains $\log_2 N$ stages through FIFOs. Port allocation (\S~\ref{sec:ports-selection}) enables simultaneous reads and writes per bank, while II$=$1 also requires a compatible arithmetic pipeline.

The banked pipeline follows Pease's organization~\cite{pease1968adaptation}: every stage reads pairs $(j,j+N/2)$ and writes results at $2j$ and $2j+1$, preparing the same $N/2$-stride pattern so all stages reuse one buffer template. Payload types and arithmetic policies select each stage's operations. Radix-4 and radix-8 stages reuse the same index-bit analysis and rank test, returning four or eight operands per butterfly instead of a \texttt{lo}/\texttt{hi} pair.

\begin{figure}[t]
\centering
\includegraphics[width=0.88\columnwidth]{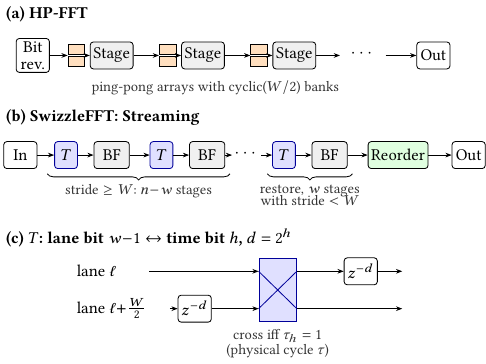}
\caption{FFT pipelines: (a) \HPFFT ping-pong arrays, (b) streaming \Name transpositions $T$ and natural-order reorder, and (c) a delay-switch-delay transposition.}
\label{fig:architecture}
\Description{HP-FFT chains input bit reversal and stages through pairs of ping-pong arrays. Streaming SwizzleFFT uses decreasing-stride transpositions and a final FFT output reorder. The third panel shows the delay-switch-delay element used by a streaming transposition.}
\end{figure}

\subsection{Streaming Transpositions}
\label{sec:streaming-transpositions}

Banking removes access conflicts, but the pipeline in \S~\ref{sec:banked-lowering} still stores full stage inputs and waits for partners $N/2$ apart at every stage. Streaming reduces this storage and startup delay by retaining decreasing butterfly strides. In Fig.~\ref{fig:architecture}(b), stages exchange $W$ values per beat through FIFOs. Each transposition $T$ delays selected lanes to align partners, with shorter delays at later stages.

Lane $\ell$ of beat $t$ carries index $i=tW+\ell$, split into $w$ lane bits and $n-w$ time bits. A transposition exchanges the time-indexed stride bit with the highest lane bit~\cite{garrido2019bitdimension}. The resulting butterfly pairs occupy lanes $(\ell,\ell+W/2)$ for $0\le\ell<W/2$.

\begin{proposition}\label{prop:dsd}
For delay $d=2^h$, Fig.~\ref{fig:architecture}(c) delays lane $\ell+W/2$ before the switch and lane $\ell$ afterward. At physical cycle $\tau$, the switch crosses iff $\tau_h=1$. Shifting output time by $d$ exchanges lane bit $w-1$ with time bit $h$, using $Wd$ storage locations.
\end{proposition}
\begin{proof}
An input at beat $t$ with lane bit $\beta=\ell_{w-1}$ and time bit $\alpha=t_h$ reaches the switch at $\tau=t+\beta d$. Since $\tau_h=\alpha\xor\beta$, its output lane bit is $\beta\xor\tau_h=\alpha$. The output delay is $(1-\alpha)d$ cycles. Subtracting the fixed delay $d$ gives logical output beat $t'=t+(\beta-\alpha)d$, replacing bit $h$ with $\beta$ and preserving all others. The linear layout is $(\ell_{w-1},t_h)\mapsto(t_h,\ell_{w-1})$. Two depth-$d$ delays per lane pair store $2d(W/2)=Wd$ samples.
\end{proof}

Transpositions before the $(n-w)$ large-stride stages form a parallel multi-path delay-commutator pipeline~\cite{garrido2022survey} with delays decreasing from $N/(2W)$ to~1, plus an $N/(2W)$-cycle restoring transposition before the $w$ within-beat stages. Total delay storage is $(1.5N-W)$ samples, and a final reorder corrects the temporal permutation and reverses bits for natural-order FFT output. The transposition template partitions lanes, retains delay arrays, and drains all transforms in one loop per FIFO-connected stage for continuous \mbox{HLS execution.}

\section{Evaluation}
\label{sec:eval}

We compare \Name with \HPFFT's parallel FFT generator~\cite{wang2025hpfft}, FlexLLM's iterative FHT kernel~\cite{zhang2026flexllm}, StreamNTT~\cite{choi2026streamntt}, and Spiral's RTL FFT baseline~\cite{milder2012spiral}. \Name offers two spatial modes sharing butterfly policies: \emph{Banked} repeats one stage buffer (\S~\ref{sec:banked-lowering}), while \emph{Streaming} uses decreasing-stride delays and switches (\S~\ref{sec:streaming-transpositions}).

Experiments use Vitis HLS and Vivado 2023.2 on an Alveo U280 (300~MHz target) with complex FP32 for FFT, real FP32 for FHT, and modular integers for NTT. We run placement and routing (P\&R) for resource counts. In RTL cycles, latency $L$ spans the first input beat through the first transform's last output beat, and interval $I$ separates transform completions. At routed $f$ (Hz), latency is $L/f$ seconds and throughput is $f/I$ transforms/s or $Nf/I$ samples/s.

\noindent\textbf{AI Use.} The linear layout abstraction and the frontend interface were fully developed by humans. We leveraged the help of Claude Code (Opus 5.5) to implement the HLS library and \mbox{conduct experiments.}

\begin{table}[t]
\centering
\caption{FFT and normalized FHT at $W=32$. Routed $f$ is in MHz, transform interval $I$ counts cycles, and BRAM counts 18-Kbit blocks.}
\label{tab:library-resources}
\footnotesize
\renewcommand{\arraystretch}{0.85}
\setlength{\aboverulesep}{0.25ex}
\setlength{\belowrulesep}{0.25ex}
\setlength{\tabcolsep}{2pt}
\begin{tabular}{@{}lrrrrrrrr@{}}
\toprule
\textbf{Design} & \textbf{\boldmath $f$} & \textbf{\boldmath $I$} & \makecell{\textbf{Latency}\\\textbf{($\mu$s)}} & \makecell{\textbf{Throughput}\\\textbf{(Gsamples/s)}} & \textbf{LUT} & \textbf{FF} & \textbf{DSP} & \textbf{BRAM} \\
\midrule
\multicolumn{9}{c}{$\mathrm{FFT},\ N=1{,}024,\ W=32$} \\
\HPFFT & 201.4 & 42 & 2.55 & 4.91 & 475,350 & 415,020 & 1,314 & 672 \\
Spiral & \textbf{321.5} & \textbf{32} & 1.35 & \textbf{10.29} & 341,190 & 506,821 & 856 & 576 \\
Streaming & 289.0 & \textbf{32} & \textbf{1.00} & 9.25 & 398,428 & 453,688 & 1,314 & 0 \\
Banked & 279.3 & \textbf{32} & 1.46 & 8.94 & 444,868 & 461,564 & 1,536 & 0 \\
\midrule
\multicolumn{9}{c}{$\mathrm{FHT},\ N=8{,}192,\ W=32$} \\
FlexLLM & 309.4 & 5706 & 18.43 & 0.44 & 37,611 & 33,908 & 128 & 171 \\
Iterative & \textbf{314.6} & 2340 & 7.43 & 1.10 & 40,680 & 37,174 & 128 & 128 \\
Streaming & 305.9 & \textbf{256} & \textbf{3.52} & 9.79 & 130,070 & 208,346 & 832 & 32 \\
Banked & 309.2 & \textbf{256} & 6.79 & \textbf{9.89} & 124,079 & 187,806 & 832 & 416 \\
\bottomrule
\end{tabular}
\Description{FFT at 1024 points and normalized FHT at 8192 points, both with 32 lanes. Each group compares baselines with SwizzleFFT using routed clock frequency, latency, throughput, transform interval, and exact resource counts. Maximum frequency and throughput and minimum I and latency within each group are bold, including ties.}
\end{table}

\subsection{FFT}
\label{sec:fft-results}

We compare $N=256,1{,}024$ and $W=2,4,8,16,32,64$ (\HPFFT unrolling factor $W/2$), all with natural-order interfaces including \Name's bit-reversal reorder. HLS builds use fabric FP32 add/subtract and three-DSP multipliers. Under Vitis 2023.2 on the U280, released \HPFFT~\cite{hpfftrepo} has pipelining and memory-port limits. We add static scratch arrays and function-level pipelining at $W=8$ to overlap bit reversals, and enlarge cyclic partitions at $W=16,32,64$ to relieve memory-port limits.

\begin{figure}[t]
\centering
\includegraphics[width=\columnwidth]{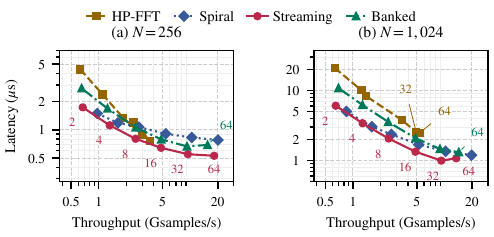}
\caption{Natural-order FFTs. Labels show streaming widths, banked $W=64$, and \HPFFT $W=32,64$ ($N=1{,}024$).}
\label{fig:library-fft}
\Description{Two logarithmic performance plots compare HP-FFT and Spiral with streaming and banked SwizzleFFT at 256 and 1024 points. Spiral uses two DSPs per multiplier and the HLS designs use three.}
\end{figure}

In Fig.~\ref{fig:library-fft}(a), streaming reaches 18.28~Gsamples/s at $N=256,W=64$, delivering up to $7.64\times$ higher throughput and $2.54\times$ lower latency than \HPFFT across six widths (banked $6.48\times$). At $N=1{,}024$ in Fig.~\ref{fig:library-fft}(b), streaming achieves up to $2.52\times$ higher throughput and $4.06\times$ lower latency (banked $2.68\times$), reaching 13.47~Gsamples/s at $W=64$ where lower clock raises latency.

Both \Name pipelines sustain $I=N/W$ via continuous batch loops and independent accesses. \HPFFT's 2024.2 synthesis reports give this interval, whereas our 2023.2 RTL runs add 10--13.5 cycles for pipeline drain and restart. Banked \Name avoids this overhead by overlapping stage reads and writes, raising throughput especially for few-beat transforms. Startup still waits for buffered partners, while \HPFFT's ping-pong buffers wait for a full transform, and streaming cuts latency further with \mbox{decreasing delays.}

Spiral sustains $I=N/W$ using custom two-DSP round-toward-zero multipliers. In Fig.~\ref{fig:library-fft}, streaming \Name achieves $0.68$--$0.93\times$ Spiral's throughput across both sizes and six widths, with 7.6--39.8\% fewer latency cycles and latency from 33.6\% lower to 20.8\% higher. HLS FIFO stall control can create high-fanout register-enable paths, a possible source of \Name's lower routed frequency and throughput at equal intervals.

At $W=32$ in Table~\ref{tab:library-resources}, streaming \Name eliminates BRAM at equal DSPs and 16.2\% fewer LUTs than \HPFFT, while short delays and pipeline state raise FFs. Banked's uniform pairing needs general twiddle multipliers at more sites, raising DSPs. Against Spiral, streaming saves BRAM and FFs but uses more LUTs.

\begin{table}[t]
\centering
\caption{Radix-4/8 streaming \Name vs. Spiral ($N=1{,}024$, two-DSP, ours\,/\,Spiral). Radix-8 uses $8{\times}8{\times}8{\times}2$ stages.}
\label{tab:library-radix}
\footnotesize
\renewcommand{\arraystretch}{0.85}
\setlength{\aboverulesep}{0.25ex}
\setlength{\belowrulesep}{0.25ex}
\setlength{\tabcolsep}{2.5pt}
\begin{tabular}{@{}rrrrrrr@{}}
\toprule
\textbf{Radix} & \textbf{\boldmath $W$} & \makecell{\textbf{Latency}\\\textbf{(cycles)}} & \makecell{\textbf{Throughput}\\\textbf{(Gsamples/s)}} & \textbf{DSP} & \makecell{\textbf{LUT}\\\textbf{ratio}} & \textbf{BRAM} \\
\midrule
4 & 8  & 621 / 710 & 2.46 / 2.88 & 184 / 192 & 1.17 & 52 / 132 \\
4 & 16 & 376 / 469 & 4.81 / 5.17 & 344 / 336 & 1.20 & 48 / 232 \\
4 & 32 & 253 / 349 & 9.57 / 10.38 & 680 / 672 & 1.18 & 0 / 416 \\
\midrule
8 & 8  & 658 / 759 & 2.52 / 3.04 & 184 / 168 & 1.19 & 44 / 116 \\
8 & 16 & 405 / 516 & 4.81 / 5.56 & 316 / 336 & 1.17 & 52 / 232 \\
8 & 32 & 278 / 392 & 8.95 / 10.65 & 632 / 672 & 1.16 & 0 / 408 \\
\bottomrule
\end{tabular}
\Description{Radix-4 and radix-8 1024-point streaming SwizzleFFT compared with Spiral at widths 8, 16, and 32 using two-DSP multipliers. Each row reports paired latency cycles, throughput in Gsamples per second, DSP count, LUT ratio, and 18-Kbit BRAM count.}
\end{table}

Because layout analysis operates on index bits, the same bank maps and rank checks extend to radix-4 and radix-8 stages. Table~\ref{tab:library-radix} compares natural-order $N=1{,}024$ streaming \Name against Spiral at $W=8,16,32$ with two-DSP multipliers, using the stage-by-stage mixed-radix factorization $8{\times}8{\times}8{\times}2$ for radix-8. \Name cuts latency cycles by $1.14$--$1.38\times$ (radix-4) and $1.15$--$1.41\times$ (radix-8) at $0.85$--$0.93\times$ and $0.83$--$0.86\times$ of Spiral's throughput, matching DSPs closely with $1.16$--$1.20\times$ LUTs and zero BRAM at $W=32$.

\begin{table}[t]
\centering
\caption{Radix-2 FFT ablation ($N=1{,}024, W=64$, three-DSP multipliers). $I$ and $L$ are in cycles, throughput in Gsamples/s.}
\label{tab:library-ablation}
\footnotesize
\renewcommand{\arraystretch}{0.85}
\setlength{\aboverulesep}{0.25ex}
\setlength{\belowrulesep}{0.25ex}
\setlength{\tabcolsep}{2.2pt}
\begin{tabular}{@{}lrrrrrr@{}}
\toprule
\textbf{Variant} & \textbf{II} & \textbf{\boldmath $I$} & \textbf{\boldmath $L$} & \textbf{Throughput} & \textbf{LUT} & \textbf{FF} \\
\midrule
Ours, Banked & \textbf{1} & \textbf{16} & 295 & \textbf{14.35} & 854,734 & 916,320 \\
Ours, Streaming & \textbf{1} & \textbf{16} & \textbf{227} & 13.47 & \textbf{781,427} & \textbf{879,417} \\
No overlap & \textbf{1} & \textbf{16} & 365 & 13.79 & 855,141 & 916,841 \\
Runtime writes & 2 & 31 & 418 & 6.26 & 869,237 & 881,601 \\
Cyclic, HLS default & \textbf{1} & \textbf{16} & 385 & 11.67 & 975,253 & 1,368,230 \\
\bottomrule
\end{tabular}
\Description{Ablation study on a 1024-point, 64-lane radix-2 FFT with three-DSP multipliers comparing banked and streaming SwizzleFFT against variants without read-write overlap, with runtime write bank indices, and with HLS default cyclic banking.}
\end{table}

Table~\ref{tab:library-ablation} ablates key design choices on a 1,024-point radix-2 FFT at $W=64$. Read/write overlap lowers latency, as disabling it raises latency by 24\%. Constant bank indices are essential for full throughput: with dynamic write indices, HLS cannot prove writes target distinct banks and schedules II$=$2, cutting throughput by 56\% and raising latency by 42\%. Cyclic banking reaches II$=$1, but HLS's default conflict fix adds addressing overhead, raising latency by 31\%, cutting throughput by 19\%, and costing 14\% more LUTs and 49\% more FFs. Streaming transpositions improve the latency tradeoff via decreasing delays, cutting latency by 23\% at equal $I$ within 6\% of banked throughput.

\begin{table*}[t]
\centering
\caption{NTT performance and resources per core. Routed $f$ is in MHz, $L$ and $I$ in RTL cycles, and throughput in Mtransforms/s.}
\label{tab:library-ntt}
\footnotesize
\renewcommand{\arraystretch}{0.85}
\setlength{\aboverulesep}{0.25ex}
\setlength{\belowrulesep}{0.25ex}
\setlength{\tabcolsep}{3.5pt}
\begin{tabular}{@{}rrrlrrrrrrrr@{}}
\toprule
\textbf{\boldmath $N$} & \textbf{\boldmath $Q$} & \textbf{\boldmath $W$} & \textbf{Design} & \textbf{\boldmath $f$} & \textbf{\boldmath $L$} & \textbf{\boldmath $I$} & \textbf{Throughput} & \textbf{LUT} & \textbf{FF} & \textbf{DSP} & \textbf{BRAM} \\
\midrule
256 & 7,681 & 32 & StreamNTT core & 335.2 & \textbf{88} & 12 & 27.93 & 30,805 & \textbf{24,656} & 128 & 27 \\
256 & 7,681 & 32 & Streaming & 322.9 & 113 & \textbf{8} & 40.36 & \textbf{23,881} & 29,674 & 128 & \textbf{0} \\
256 & 7,681 & 32 & Banked & \textbf{352.1} & 117 & \textbf{8} & \textbf{44.01} & 26,056 & 24,839 & \textbf{127} & \textbf{0} \\
\midrule
256 & 8,380,417 & 16 & StreamNTT core & \textbf{350.3} & \textbf{135} & 20 & 17.52 & 24,228 & \textbf{31,251} & 128 & 32 \\
256 & 8,380,417 & 16 & Streaming & 333.1 & 153 & \textbf{16} & \textbf{20.82} & \textbf{20,224} & 33,177 & 128 & \textbf{0} \\
256 & 8,380,417 & 16 & Banked & 328.7 & 173 & \textbf{16} & 20.54 & 25,136 & 34,506 & \textbf{125} & \textbf{0} \\
\midrule
1,024 & 12,289 & 16 & StreamNTT core & 350.0 & \textbf{282} & 68 & 5.15 & 22,457 & 24,038 & \textbf{80} & 40 \\
1,024 & 12,289 & 16 & Streaming & \textbf{395.9} & 339 & \textbf{64} & \textbf{6.19} & \textbf{17,748} & 21,535 & \textbf{80} & \textbf{0} \\
1,024 & 12,289 & 16 & Banked & 316.6 & 481 & \textbf{64} & 4.95 & 24,030 & \textbf{16,773} & \textbf{80} & \textbf{0} \\
\midrule
1,024 & 3,221,225,473 & 8 & StreamNTT core & 311.0 & \textbf{510} & 132 & 2.36 & 33,980 & 30,943 & \textbf{160} & 40 \\
1,024 & 3,221,225,473 & 8 & Streaming & 344.8 & 577 & \textbf{128} & 2.69 & 20,319 & 30,141 & \textbf{160} & \textbf{17} \\
1,024 & 3,221,225,473 & 8 & Banked & \textbf{359.8} & 875 & \textbf{128} & \textbf{2.81} & \textbf{19,005} & \textbf{21,472} & \textbf{160} & 92 \\
\bottomrule
\end{tabular}
\Description{A combined comparison of clock frequency, measured latency and transform interval, derived throughput, and resources for one StreamNTT core and both SwizzleFFT organizations at four configurations.}
\end{table*}

\subsection{FHT}
\label{sec:fht-results}

\begin{figure}[t]
\centering
\includegraphics[width=\columnwidth]{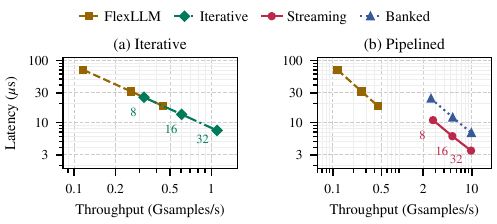}
\caption{FHTs ($N=8{,}192$): (a) iterative reuse and (b) spatial pipelines (Iterative, Streaming, Banked are \Name).}
\label{fig:library-fht}
\Description{Two panels compare FlexLLM with iterative, streaming, and banked SwizzleFFT using DSP addition and subtraction in every design. All four designs have complete results at 8, 16, and 32 lanes.}
\end{figure}

We compare normalized $N=8{,}192$ FHTs at $W=8,16,32$. FlexLLM and iterative \Name reuse $W$ butterflies across 13 stages with DSP add/subtract and $\sqrt{N}$ scaling. \Name uses $2W$ banks behind a $W$-value interface, while FlexLLM's lane-major permutation preserves the Hadamard matrix without an extra transpose.

Iterative \Name removes FlexLLM's per-stage shuffle copy, raising throughput up to $2.78\times$ and lowering latency in Fig.~\ref{fig:library-fht}(a). Swizzled buffers supply pairs directly and write the alternate block, cutting storage from three blocks to two and saving up to 28.9\% BRAM at equal DSPs with modest LUT and FF overhead in Table~\ref{tab:library-resources}. This gain persists without normalization.

In Fig.~\ref{fig:library-fht}(b), spatial pipelines replicate $W/2$ butterflies across 13 stages. Streaming hits $I=N/W$ and up to $23.8\times$ FlexLLM's throughput using $6.5\times$ its DSPs, with decreasing delays limiting storage and startup. Banked matches interval and DSPs but doubles latency cycles and uses more BRAM while saving LUTs and FFs.

\subsection{NTT}
\label{sec:ntt-results}

Table~\ref{tab:library-ntt} compares one StreamNTT core with \Name at matched $N$, $Q$, $W$, and bit width, keeping internal FIFOs and excluding HBM loaders. All compute forward negacyclic transforms with bit-reversed output. StreamNTT uses preset roots while \Name derives them from the smallest quadratic nonresidue, permuting evaluation points at $N=256$ and matching at $N=1{,}024$.

\Name leads throughput in every configuration. Continuous batch loops give both pipelines $I=N/W$, whereas StreamNTT has a four-cycle gap between transforms even with an always-ready sink. This shorter interval and routed clock give streaming up to $1.44\times$ higher throughput. Streaming wins at $W=16$ via higher clock, while banked wins at $W=32$ and $W=8$. Streaming adds 2.0--33.3\% startup latency filling separate stages, transpositions, and reorder, whereas StreamNTT merges final stages.

Decreasing delays and per-site twiddle ROMs save storage and selection logic over StreamNTT's commutators. Streaming saves up to 40.2\% LUTs at equal DSPs and less BRAM, though FIFO and delay state raise FFs at \mbox{$N=256$.} Banked's full buffers raise startup cycles and BRAM at the 32-bit modulus. Normalized by resources across all four configurations, streaming delivers $1.42$--$1.91\times$ StreamNTT's throughput per LUT, $1.12$--$1.34\times$ per FF, and $1.14$--$1.44\times$ per DSP, while banked reaches $0.90$--$2.13\times$ per LUT.

\section{Related Work}
\label{sec:related}

\noindent\textbf{GPU Layouts.} CUTLASS composes XOR swizzles with CuTe~\cite{cecka2026cute}, TurboFNO swizzles FFT-GEMM shared memory~\cite{wu2025turbofno}, and Linear Layouts builds GPU XOR swizzles~\cite{zhou2025linear}. \Name specializes linear layouts for HLS designs, proves minimal address XORs, and lowers accesses to constant banks and swaps.

\noindent\textbf{FFT.} FFT processors avoid conflicts via parity and XOR banking~\cite{johnson1992conflict,hsiao2010generalized,takala2003conflict}, while RAM-and-switch networks realize linear permutations~\cite{puschel2009permuting,serre2016optimal}. Bit-dimension permutations structure parallel MDC FFTs~\cite{garrido2019bitdimension,garrido2022survey}, underpinning Spiral and SGen RTL~\cite{milder2012spiral,serre2019dsl}.

In HLS, \HPFFT matches templated unrolling to cyclic partitions~\cite{wang2025hpfft}, while Xu et al. build RAM-and-switch datapaths with external control sequences~\cite{xu2017optimizing}. Beyond individual XOR maps or fixed permutation schedules, \Name unifies banking, streaming transpositions, and reordering in a reusable linear-layout contract that certifies conflict freedom and derives constant-bank accesses and lane swaps across FFT, FHT, and NTT. Unlike Vitis SSR FFT, which exposes monolithic transforms and ties parallelism to radix~\cite{amd2022ssrfft}, \Name exposes reusable memory components below the transform and decouples $W$ from radix across radix-2/4/8 stages, enabling schedule-level reuse in custom kernels like iterative FHT that a complete FFT core cannot provide. In \HPFFT's evaluation~\cite{wang2025hpfft}, AMD's LogiCORE IP~\cite{amd2026pg109} trails \HPFFT.

\section{Conclusion}
\label{sec:conclusion}

\Name is a reusable HLS library built on linear layouts, compile-time conflict checks, and minimum-XOR bank maps. Different butterfly transforms share its buffers and transpositions, improving throughput with measured latency and \mbox{resource tradeoffs}.

\noindent\rule{0pt}{11pt}\textbf{ACKNOWLEDGMENTS} -- This work is supported in part by ACE, one of the seven centers in JUMP 2.0, a Semiconductor Research Corporation (SRC) program sponsored by DARPA, NSF Award~\#2403135, and a research gift from AMD. We thank Chengyue Wang and Jiahao Zhang for the discussion of \HPFFT.

\label{body-end}
\typeout{BODYEND: body ends on page \thepage}

\clearpage
\bibliographystyle{plain}
\balance
\bibliography{refs}

\begin{thebibliography}{10}

\bibitem{amd2026pg109}
{AMD}.
\newblock {Fast Fourier Transform LogiCORE IP Product Guide (PG109), v9.1}.
\newblock [Online]. Available: \url{https://docs.amd.com/r/en-US/pg109-xfft},
  2026.

\bibitem{amd2025ug1399}
{AMD}.
\newblock {Vitis High-Level Synthesis User Guide (UG1399), v2025.2}.
\newblock [Online]. Available:
  \url{https://docs.amd.com/r/2025.2-English/ug1399-vitis-hls/pragma-HLS-array_partition},
  2026.

\bibitem{amd2022ssrfft}
{AMD/Xilinx}.
\newblock {Vitis DSP Library: 1-Dimensional (Line) SSR FFT L1 FPGA Module}.
\newblock [Online]. Available:
  \url{https://xilinx.github.io/Vitis_Libraries/dsp/2022.1/user_guide/L1.html},
  2022.

\bibitem{cecka2026cute}
Cris Cecka.
\newblock {CuTe Layout Representation and Algebra}.
\newblock {\em arXiv preprint arXiv:2603.02298}, 2026.

\bibitem{allo2024}
Hongzheng Chen, Niansong Zhang, Shaojie Xiang, Zhichen Zeng, Mengjia Dai, and
  Zhiru Zhang.
\newblock {Allo: A Programming Model for Composable Accelerator Design}.
\newblock {\em Proc. ACM Program. Lang. (PLDI)}, 2024.

\bibitem{chen2022cfntt}
Xiangren Chen, Bohan Yang, Shouyi Yin, Shaojun Wei, and Leibo Liu.
\newblock {CFNTT: Scalable Radix-2/4 NTT Multiplication Architecture with an
  Efficient Conflict-Free Memory Mapping Scheme}.
\newblock {\em IACR Trans. Cryptogr. Hardw. Embed. Syst.}, 2022.

\bibitem{choi2026streamntt}
Young-Kyu Choi, Hyunwoo Park, Wei He, and Sunwoong Kim.
\newblock {StreamNTT: A High-Throughput, HLS-Based Streaming NTT Accelerator
  for HBM-Equipped FPGAs}.
\newblock {\em Design, Automation \& Test in Europe Conf. (DATE)}, 2026.

\bibitem{cong2011hls}
Jason Cong, Bin Liu, Stephen Neuendorffer, Juanjo Noguera, Kees Vissers, and
  Zhiru Zhang.
\newblock {High-Level Synthesis for FPGAs: From Prototyping to Deployment}.
\newblock {\em IEEE Trans. Comput.-Aided Des. Integr. Circuits Syst.}, 2011.

\bibitem{cooley1965algorithm}
James~W. Cooley and John~W. Tukey.
\newblock {An Algorithm for the Machine Calculation of Complex Fourier Series}.
\newblock {\em Math. Comput.}, 1965.

\bibitem{elkady2022multiplier}
Alexander El-Kady, Apostolos~P. Fournaris, Evangelos Haleplidis, and Vassilis
  Paliouras.
\newblock {High-Level Synthesis Design Approach for Number-Theoretic
  Multiplier}.
\newblock {\em IFIP/IEEE Int'l Conf. on Very Large Scale Integration
  (VLSI-SoC)}, 2022.

\bibitem{frailong1985xor}
Jean-Marc Frailong, William Jalby, and Jacques Lenfant.
\newblock {XOR-Schemes: A Flexible Data Organization in Parallel Memories}.
\newblock {\em Int'l Conf. on Parallel Processing (ICPP)}, 1985.

\bibitem{garrido2022survey}
Mario Garrido.
\newblock {A Survey on Pipelined FFT Hardware Architectures}.
\newblock {\em J. Signal Process. Syst.}, 2022.

\bibitem{garrido2019bitdimension}
Mario Garrido, Jes{\'u}s Grajal, and Oscar Gustafsson.
\newblock {Optimum Circuits for Bit-Dimension Permutations}.
\newblock {\em IEEE Trans. Very Large Scale Integr. (VLSI) Syst.}, 2019.

\bibitem{he2026streamnttbenchmark}
Wei He, Young-Kyu Choi, Hyunwoo Park, and Sunwoong Kim.
\newblock {Benchmarking StreamNTT with a Verilog-to-Routing Toolchain}.
\newblock {\em arXiv preprint arXiv:2609.23116}, 2026.

\bibitem{hsiao2010generalized}
Chen-Fong Hsiao, Yuan Chen, and Chen-Yi Lee.
\newblock {A Generalized Mixed-Radix Algorithm for Memory-Based FFT
  Processors}.
\newblock {\em IEEE Trans. Circuits Syst. II}, 2010.

\bibitem{johnson1992conflict}
L.~G. Johnson.
\newblock {Conflict Free Memory Addressing for Dedicated FFT Hardware}.
\newblock {\em IEEE Trans. Circuits Syst. II}, 1992.

\bibitem{milder2012spiral}
Peter Milder, Franz Franchetti, James~C. Hoe, and Markus P{\"u}schel.
\newblock {Computer Generation of Hardware for Linear Digital Signal Processing
  Transforms}.
\newblock {\em ACM Trans. Des. Autom. Electron. Syst.}, 2012.

\bibitem{pease1968adaptation}
Marshall~C. Pease.
\newblock {An Adaptation of the Fast Fourier Transform for Parallel
  Processing}.
\newblock {\em J. ACM}, 1968.

\bibitem{puschel2009permuting}
Markus P{\"u}schel, Peter~A. Milder, and James~C. Hoe.
\newblock {Permuting Streaming Data Using RAMs}.
\newblock {\em J. ACM}, 2009.

\bibitem{serre2016optimal}
Fran{\c{c}}ois Serre, Thomas Holenstein, and Markus P{\"u}schel.
\newblock {Optimal Circuits for Streamed Linear Permutations Using RAM}.
\newblock {\em Int'l Symp. on Field-Programmable Gate Arrays (FPGA)}, 2016.

\bibitem{serre2019dsl}
Fran{\c{c}}ois Serre and Markus P{\"u}schel.
\newblock {DSL-Based Hardware Generation with Scala: Example Fast Fourier
  Transforms and Sorting Networks}.
\newblock {\em ACM Trans. Reconfigurable Technol. Syst.}, 2019.

\bibitem{shah2024flashattention3}
Jay Shah, Ganesh Bikshandi, Ying Zhang, Vijay Thakkar, Pradeep Ramani, and Tri
  Dao.
\newblock {FlashAttention-3: Fast and Accurate Attention with Asynchrony and
  Low-Precision}.
\newblock {\em Conf. on Neural Information Processing Systems (NeurIPS)}, 2024.

\bibitem{takala2003conflict}
Jarmo~H. Takala, Tuomas~S. J{\"a}rvinen, and Harri~T. Sorokin.
\newblock {Conflict-Free Parallel Memory Access Scheme for FFT Processors}.
\newblock {\em IEEE Int'l Symp. on Circuits and Systems (ISCAS)}, 2003.

\bibitem{tseng2024quip}
Albert Tseng, Jerry Chee, Qingyao Sun, Volodymyr Kuleshov, and Christopher
  {De~Sa}.
\newblock {QuIP\#: Even Better LLM Quantization with Hadamard Incoherence and
  Lattice Codebooks}.
\newblock {\em Int'l Conf. on Machine Learning (ICML)}, 2024.

\bibitem{hpfftrepo}
{UCLA VAST Lab}.
\newblock {HP-FFT-HLS}.
\newblock [Online]. Available: \url{https://github.com/UCLA-VAST/HP-FFT-HLS},
  2025.

\bibitem{wang2025hpfft}
Chengyue Wang, Jiahao Zhang, Yingquan Wu, and Jason Cong.
\newblock {HP-FFT: A General High-Performance FFT Generator Using High-Level
  Synthesis}.
\newblock {\em IEEE Symp. on Field-Programmable Custom Computing Machines
  (FCCM)}, 2025.

\bibitem{wu2025turbofno}
Shixun Wu, Yujia Zhai, Huangliang Dai, Yue Zhu, Haiyang Hu, and Zizhong Chen.
\newblock {TurboFNO: High-Performance Fourier Neural Operator with Fused
  FFT-GEMM-iFFT on GPU}.
\newblock {\em Int'l Conf. for High Performance Computing, Networking, Storage
  and Analysis (SC)}, 2025.

\bibitem{xu2017optimizing}
Guanglin Xu, Tze~Meng Low, James~C. Hoe, and Franz Franchetti.
\newblock {Optimizing FFT Resource Efficiency on FPGA Using High-Level
  Synthesis}.
\newblock {\em IEEE High Performance Extreme Computing Conf. (HPEC)}, 2017.

\bibitem{zhang2026flexllm}
Jiahao Zhang, Zifan He, Nicholas Fraser, Michaela Blott, Yizhou Sun, and Jason
  Cong.
\newblock {FlexLLM: Composable HLS Library for Flexible Hybrid LLM Accelerator
  Design}.
\newblock {\em arXiv preprint arXiv:2601.15710}, 2026.

\bibitem{zhou2025linear}
Keren Zhou, Mario Lezcano-Casado, Adam~P. Goucher, Akhmed Rakhmati, Jeff Niu,
  Justin Lebar, Pawel Szczerbuk, Peter Bell, Phil Tillet, Thomas Raoux, and
  Zahi Moudallal.
\newblock {Linear Layouts: Robust Code Generation of Efficient Tensor
  Computation Using $\mathbb{F}_2$}.
\newblock {\em Int'l Conf. on Architectural Support for Programming Languages
  and Operating Systems (ASPLOS)}, 2026.

\end{thebibliography}

\end{document}